\documentclass[aps,pre,twocolumn,superscriptaddress,floatfix]{revtex4-2}
\usepackage{graphicx}
\usepackage{epstopdf}
\usepackage{epsfig}
\usepackage{amsmath,amssymb}
\usepackage{xcolor}
\usepackage{float}
\usepackage{url}
\usepackage[colorlinks=true,linkcolor=blue!50!black,citecolor=blue!50!black,urlcolor=blue!50!black]{hyperref}
\newcommand{\Pe}{\mathrm{Pe}}

\begin{document}

\title{Phase Separation of Active Particle Systems in the Presence of Static and Dynamic Obstacles}

\author{Mohit Anand Madhesia}
\email{mohitanandmadhesia.rs.phy23@itbhu.ac.in}
\affiliation{Indian Institute of Technology (BHU) Varanasi, India 221005}

\author{Shambhavi Dikshit}
\email{shambhavi@as.edu.tw }
\affiliation{Indian Institute of Technology (BHU) Varanasi, India 221005}
\affiliation{ Institute of Physics, Academia Sinica, Taipei, Taiwan}

\author{Divya Kushwaha}
\email{divyakushwaha.rs.phy22@itbhu.ac.in}
\affiliation{Indian Institute of Technology (BHU) Varanasi, India 221005}

\author{Shradha Mishra}
\email[]{smishra.phy@itbhu.ac.in}
\affiliation{Indian Institute of Technology (BHU) Varanasi, India 221005}
\date{\today}

\begin{abstract}
Collections of self-driven particles are known to exhibit rich collective behaviour, including spontaneous phase separation into dilute and dense regions even in the absence of attractive interactions. The onset of such phase separation is typically controlled by activity and density in homogeneous environments. In this work, we investigate how spatial heterogeneities influence the collective behaviour of self-propelled particles by introducing a single obstacle into the system. We find that a single fixed obstacle enhances motility-induced phase separation: it induces coexistence between low-density and high-density regions at lower packing fractions and at higher Peclet numbers than those at which the homogeneous system phase separates. The obstacle-induced dense region is a bulk phase, with the same coexisting densities as in the homogeneous system. When the obstacle is removed, the dense phase survives: the homogeneous state is metastable, and the obstacle acts as a heterogeneous nucleation site. 
A passive or slowly moving obstacle still seeds the dense phase, more weakly than a fixed one, whereas an obstacle that moves faster than the particles suppresses phase separation, even below the level of the clean system.   The mean-squared displacement shows that the obstacle's own diffusion grows strongly with its activity, while the particles' long-time diffusion follows the bulk state. Our results highlight the sensitivity of active phase behaviour to environmental heterogeneity and provide insight into how inclusions can be used to control collective states in active systems.
\end{abstract}

\maketitle

\section{Introduction}

The study of active matter encompasses a broad class of systems driven far from equilibrium, in which energy is continuously supplied at the level of individual constituents and converted into mechanical work \cite{ramaswamy2010mechanics,shaebani2020computational}. Such systems span a wide range of length scales, from microscopic assemblies of motile particles \cite{rappel1999self, berg2004coli} to macroscopic collectives \cite{vicsek1995novel, ballerini2008interaction}, and display a variety of striking emergent phenomena. These include collective coherent motion \cite{vicsek2001question, couzin2005effective, sokolov2007concentration, kudrolli2008swarming}, phase separation \cite{fily2012athermal}, and spontaneous pattern formation \cite{gopinath2012dynamical}, among others. The richness of behaviours exhibited by active systems has made them a central topic of interest across physics, biology, and soft condensed matter over the past two decades.

A paradigmatic theoretical model in this context is that of Active Brownian Particles (ABPs), which represent self-propelled particles moving with a persistent direction subject to rotational diffusion. Despite their minimal interactions---typically limited to short-range steric repulsion---ABPs are known to exhibit collective phenomena absent in equilibrium systems. A large body of numerical and experimental studies \cite{cates2015motility,fily2014freezing, speck2014effective, buttinoni2013dynamical, palacci2013living} has established that ABPs undergo motility-induced phase separation (MIPS), wherein the system spontaneously separates into dense, cluster-like regions coexisting with a dilute, gas-like phase.

MIPS arises from a purely nonequilibrium self-trapping mechanism originating from the interplay between persistent self-propulsion and excluded-volume interactions. As particles accumulate in locally dense regions, their effective propulsion speed is reduced, leading to further accumulation and eventual phase separation. Previous studies have shown that the onset of MIPS depends sensitively on control parameters such as the particle packing fraction and the strength of activity, often quantified by the Peclet number \cite{wysocki2014cooperative,zottl2014hydrodynamics,stenhammar2014phase,redner2013structure}. In particular, phase separation is typically observed beyond critical values of these parameters, highlighting the inherently collective and dynamical nature of the transition.

Beyond studies of clean, homogeneous active systems, the role of environmental heterogeneity and disorder has emerged as an important direction in active matter research~\cite{bechinger2016active,pincce2016disorder}. In many realistic settings, active particles move through complex landscapes containing obstacles or structural disorder, which can strongly influence their transport, collective dynamics, and steady-state organisation. Previous work on active run-and-tumble and self-propelled particles moving through disordered environments composed of fixed obstacles has demonstrated that phenomena such as transport, clustering, and jamming depend sensitively on obstacle density and spatial arrangement~\cite{reichhardt2014active,hyun2026active}. A wide range of numerical and experimental studies have further explored the dynamics of active particles in crowded or disordered media~\cite{Kushwaha2026,chepizhko2013diffusion,morin2017diffusion,sandor2017dynamic,peruani2018cold,reichhardt2018clogging,moore2023active}.\\

{Experiments have demonstrated that isolated obstacles can significantly influence the motion and accumulation of active particles. Chemically propelled microrods can become trapped in persistent orbits around spherical obstacles \cite{takagi2014hydrodynamic}, while experiments
on swimming bacteria near circular micropillars have
revealed a strong dependence of particle trapping on
boundary curvature \cite{sipos2015hydrodynamic}. Furthermore, experiments on self-propelled Janus colloids have shown that particle accumulation near a confining wall can occur even in the absence of bulk phase separation \cite{fins2024steer}. Numerical studies
have also demonstrated that a passive rod-like seed
can accelerate heterogeneous nucleation and promote
phase separation in active suspensions
\cite{du2020rod}. However, the conditions under which
an isolated obstacle promotes or suppresses bulk
phase separation, particularly when the obstacle
itself is mobile or self-propelled, remain less
well understood.}\\
 In this work, we investigate how a single obstacle modifies the properties of a system of Active Brownian Particles. We consider three types of obstacle: (i) quenched in space, (ii) mobile and interacting, and (iii) active. By systematically varying the obstacle size, the particle packing fraction, and the activity (quantified by the Peclet number), we demonstrate that even a localised, static heterogeneity can have a pronounced impact on the collective behaviour of the system.

Our results show that the presence of an obstacle enhances motility-induced phase separation compared with the clean system. With a fixed obstacle, phase separation occurs at lower packing fractions and over a wider range of Peclet numbers than in the clean system, and the coexisting densities agree with those of the clean system where both phase separate. Removing the obstacle from phase-separated states shows that it acts as a heterogeneous nucleation site for a metastable homogeneous state, and a finite-size analysis confirms that the induced dense region is a bulk phase. We rationalise where the obstacle acts by a simple flux-balance criterion, and characterise mobile and active obstacles through the onset and steady state of phase separation and the mean-squared displacement of particles and the obstacle.

We organise the paper as follows: In Sec.~\ref{sec:model} we describe the model and the simulation method. Section~\ref{sec:results} discusses our findings, and in Sec.~\ref{sec:conclusion} we conclude. Appendix~\ref{app:flux} derives the threshold criterion, and Appendix~\ref{app:movies} describes the supplemental movies.

\begin{figure*}[t]
\centering

\includegraphics[width=0.78\textwidth]{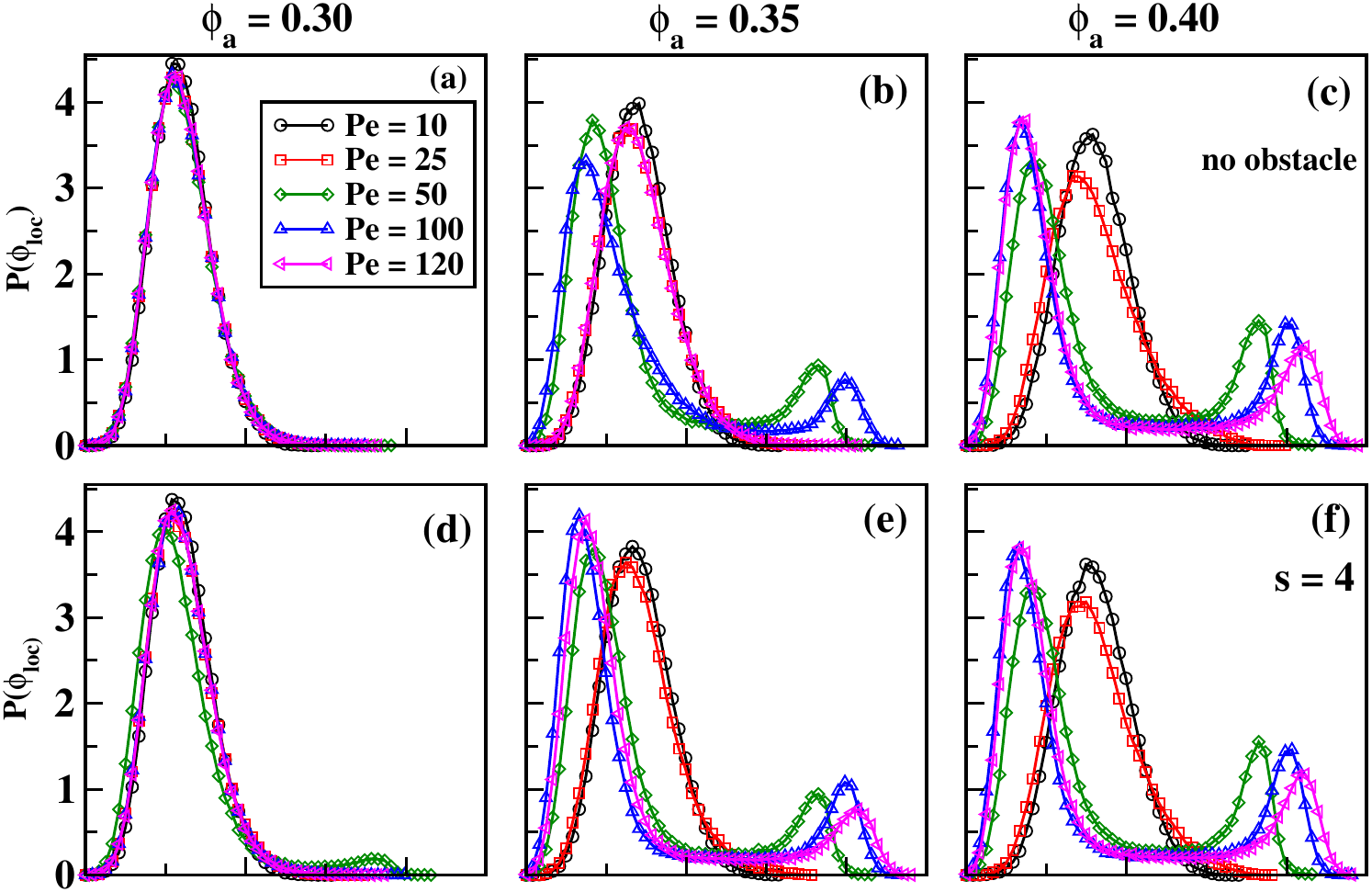}

\vspace{0.3cm}

\includegraphics[width=0.78\textwidth]{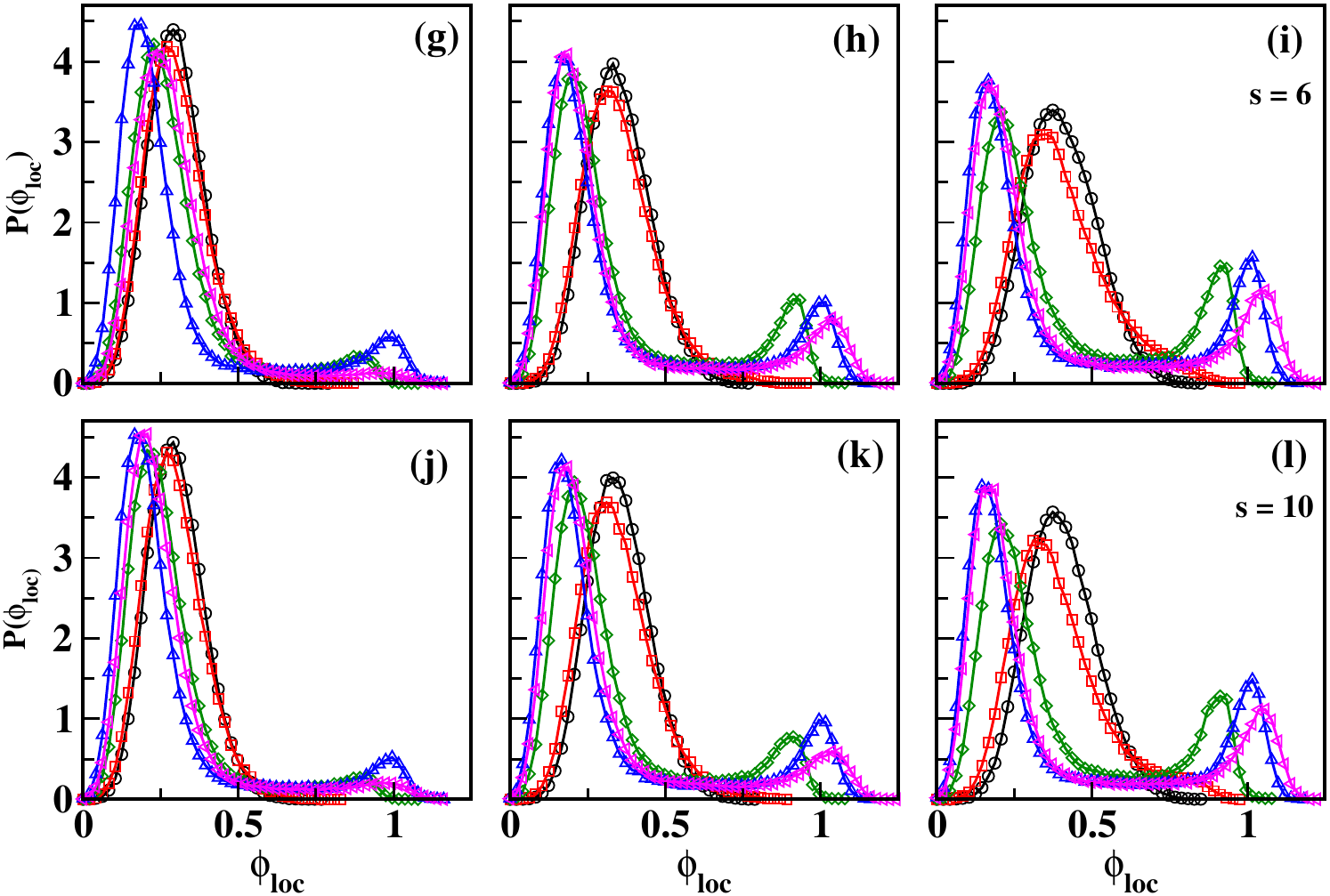}

\caption{Steady-state distributions of the local packing fraction, $P(\phi_{\rm loc})$, for $\phi_a=0.30$, $0.35$ and $0.40$ (columns) and $\Pe=10$, $25$, $50$, $100$ and $120$ (colours). (a)--(c) No obstacle; (d)--(f), (g)--(i) and (j)--(l) fixed obstacles of size $S=4$, $6$ and $10$. The distribution is  averaged over independent runs.}

\label{fig:PA}
\end{figure*}

\section{Model}\label{sec:model}

We consider a system of self-propelled particles and an obstacle on a two-dimensional substrate. The active particles and the obstacle are modelled as discs of radius $r_a$ and $r_o$, respectively, with $r_o>r_a$. The size ratio $S=r_o/r_a$ is one of the control parameters of the model: the radius of the active particles is kept fixed and the radius of the obstacle is tuned. The second control parameter is the packing fraction of the active particles, $\phi_a = N\pi r_a^2/L^2$, where $N$ is the number of active particles. The active particles are described by their positions $\mathbf r_i(t)$ and orientations $\theta_i(t)$, which set the direction of self-propulsion; they self-propel along $\hat{\mathbf n}_i(t)=(\cos\theta_i,\sin\theta_i)$ with constant speed $v_0$. We study three cases.

\textit{Case (I) {\bf Fixed obstacle}:} the position of the obstacle is fixed (quenched). The overdamped Langevin equations for the active particles are
\begin{equation}
\frac{d\mathbf r_i}{dt} = v_0\,\hat{\mathbf n}_i(t) + \mu\sum_{j\neq i}\mathbf F_{ij}(t), \label{eq:pos}
\end{equation}
\begin{equation}
\frac{d\theta_i}{dt} = {\sqrt{2D_r}}\,\eta_i(t), \label{eq:rot}
\end{equation}
where $\eta_i(t)$ is Gaussian white noise with zero mean and $\langle\eta_i(t)\eta_j(t')\rangle=\delta_{ij}\delta(t-t')$, {so that $\langle[\theta_i(t)-\theta_i(0)]^2\rangle=2D_rt$ and $\langle\hat{\mathbf n}_i(t)\cdot\hat{\mathbf n}_i(0)\rangle=e^{-D_rt}$; $D_r$ is the rotational diffusion constant.} $\mu$ is the mobility and $\sum_{j\neq i}\mathbf F_{ij}$ is the force on particle $i$ from all particles (and the obstacle) it overlaps with. The force is obtained from the soft-repulsive pair potential $\mathbf F_{ij}=-\nabla U(r_{ij})$, with $U(r_{ij}) = K\,(r_{ij}-\sigma_{ij})^2$ for $r_{ij}\le\sigma_{ij}=r_{\alpha i}+r_{\alpha' j}$ and zero otherwise, {i.e.\ a repulsive force of magnitude $2K(\sigma_{ij}-r_{ij})$}; $r_{ij}=|\mathbf r_i-\mathbf r_j|$, $K$ is the force constant, and $r_\alpha$ is the radius of an active particle or of the obstacle for $\alpha,\alpha'=a$ or $o$. $D_r^{-1}$ sets the time over which the orientation of an active particle changes, and $l_p=v_0/D_r$ is the persistence (run) length.

\textit{Case (II): {\bf Passive obstacle}:} the obstacle interacts with the self-propelled particles and behaves as a single passive particle in a sea of self-propelled particles. The active particles obey Eqs.~(\ref{eq:pos})--(\ref{eq:rot}), and the obstacle moves according to
\begin{equation}
\frac{d\mathbf r_o}{dt} = \mu_o\sum_{j}\mathbf F_{oj}(t), \label{eq:obs}
\end{equation}
{where the mobility of the obstacle is that of an active particle divided by the size ratio, $\mu_o=\mu/S$, so that, as for a disc moving through a viscous medium, the obstacle becomes less mobile as its radius grows.}

\textit{Case (III): {\bf Active obstacle}:} the obstacle is itself self-propelled, $d\mathbf r_o/dt = v_{o}\hat{\mathbf n}_o + \mu_o\sum_j\mathbf F_{oj}$, with $\hat{\mathbf n}_o$ obeying Eq.~(\ref{eq:rot}). The system is then a mixture of active particles of two different sizes.

 We define the Peclet number of the active particles and of the obstacle as
\begin{equation}
\Pe=\frac{v_0}{D_r r_a}=\frac{l_p}{r_a},\qquad \Pe_{\rm obs}=\frac{v_o}{D_r r_o}, \label{eq:pe}
\end{equation}
i.e.\ each self-propulsion speed is measured in units of the particle's own radius. At equal speeds, $\Pe_{\rm obs}=\Pe/S$. The packing fraction $\phi_a$, the size ratio $S$ and $\Pe$ are the three tuning parameters of the model. We start from a random non-overlapping arrangement of the active particles around the obstacle in a square box with periodic boundary conditions.

\begin{table}[t]
\caption{{Simulation parameters. The standard box is used for all ensemble-averaged results; the two larger boxes, with otherwise identical parameters, are used for the finite-size analysis of Sec.~\ref{sec:tests}.}}
\label{tab:params}
\begin{ruledtabular}
\begin{tabular}{lp{5.1cm}}
$r_a$ & $0.1$ \\
force, $2K(\sigma-r)$ & $150(\sigma-r)$ \\
$\mu$, {$\mu_o$} & 1, {$1/S$} \\
$D_r$ & $0.1$, Gaussian rotational noise \\
time step $\tau$ & $10^{-3}$ \\
$v_0$, $v_o$ & $0.01\,\Pe$, $0.01\,S\,\Pe_{\rm obs}$ \\
standard box & $L=16=160\,r_a$, $N=1222$--$3259$ \\
run length, window & $t=1500$ ($D_rt=150$), $750<t\le1500$ \\
{No of ensembles} & $2-20$ \\
{finite-size analysis} & {$L=320\,r_a$ and $640\,r_a$ ($N$ up to $45\,633$), $t=3000$} \\
{$P(\phi_{\rm loc})$ sampling} & {$300$ time units in the steady state} \\
{removal runs} & {obstacle removed from a phase-separated state} \\
\end{tabular}
\end{ruledtabular}

\end{table}

{\textit{Numerical details and simulation parameters:} All simulations use the parameters summarised in Table~\ref{tab:params}: $r_a=0.1$, repulsive force $150(\sigma-r)$, time step $\tau=10^{-3}$, and Gaussian rotational noise with $D_r=0.1$, so that $v_0=0.01\,\Pe$. In the standard box of side $L=16$ ($160\,r_a$) the runs extend to $t=1500$, i.e.\ $150$ rotational relaxation times. Steady-state quantities are averaged over the second half of each run, $750<t\le1500$, and over independent runs; for selected state points, runs ten times longer gave the same steady-state values within their fluctuations. Boxes of side $L=320\,r_a$ and $640\,r_a$, i.e.\ with four and sixteen times as many particles, are used to analyse finite-size effects (Sec.~\ref{sec:tests}). At equal $\Pe$, the ratio of the repulsive stiffness to the propulsion force is $2K\sigma/v_0=3000/\Pe$ with $\sigma=2r_a$.}

\begin{figure*}[t]
\includegraphics[width=0.85\textwidth]{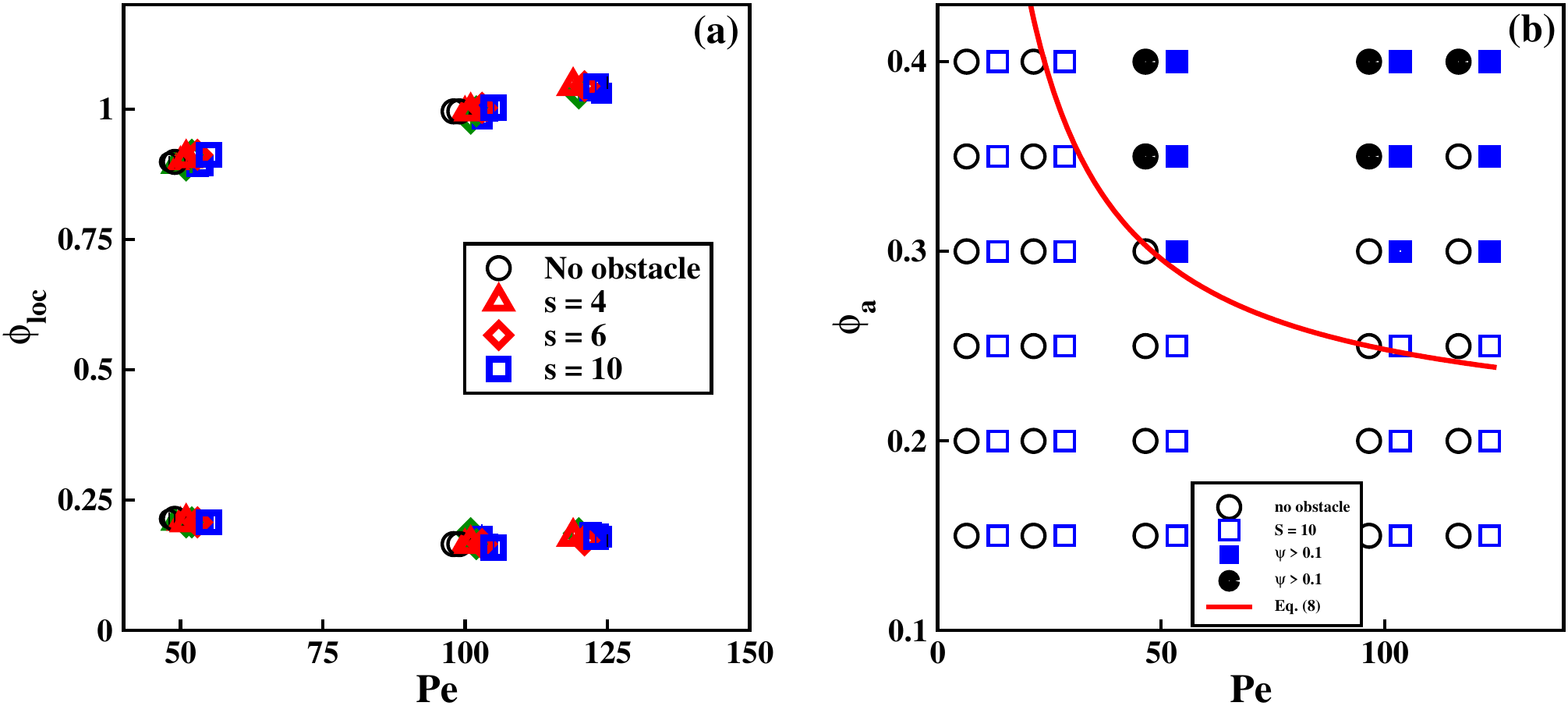}
\caption{Results for the standard box, $L = 160\,r_a$. {(a) Densities of the coexisting phases, i.e.\ positions of the gas and dense peaks of $P(\phi_{\rm loc})$, versus $\Pe$, for the clean system (open circles) and fixed obstacles $S=4$, $6$ and $10$ ($\phi_a=0.30$--$0.40$). Each point is the mean peak position over the runs with a bimodal $P(\phi_{\rm loc})$. (b) State of the system in the $(\Pe,\phi_a)$ plane, without an obstacle (circles) and with a fixed obstacle $S=10$ (squares). Filled symbols denote phase-separated states ($\psi > 0.1$) and open symbols homogeneous states
. The solid red line is the threshold given by
Eq.~(8) for $S = 10$, with $a \approx 3.3$, $b \approx 16$ and
$\phi_g \approx 0.17$.}}
\label{fig:phaseA}
\end{figure*}

{\textit{Observables:} The local packing fraction $\phi_{\rm loc}$ is measured in square cells of side $\ell\approx12r_a$ ($\ell=L/13$, $L/27$ and $L/53$ for $L=160$, $320$ and $640\,r_a$) as $\phi_{\rm loc}=n_{\rm cell}\pi r_a^2/\ell^2$, where $n_{\rm cell}$ is the number of particle centres in the cell. 

The distributions shown in  Fig.~\ref{fig:PA} and the results in Fig.~\ref{fig:phaseA} are sampled every time unit over $300$ time units in the steady state. Because the discs are soft, particles in dense clusters overlap and $\phi_{\rm loc}$ can exceed the hard-disc close-packing value $\pi/(2\sqrt3)\approx0.907$ . As an order parameter for phase separation we use the fraction of particles with at least $n_c$ overlapping neighbours,

\begin{equation}
\psi(t)=\frac1N\sum_{i=1}^{N}\mathbb{I}[\,n_i(t)\ge n_c\,],\qquad n_c=5, \label{eq:psi}
\end{equation}

where $n_i(t)$ is the number of particles $j$ with $r_{ij}\le\sigma_{ij}$ and $\mathbb{I}[\cdot]$ is the indicator function. In two dimensions a close-packed particle has six neighbours, so this criterion selects particles inside the dense, jammed region rather than on the cluster surface or in the gas. We also record the size of the largest cluster of touching particles. The mean-squared displacement (MSD) of the particles is
\begin{eqnarray}
\langle\Delta r^2(t)\rangle&=&\Big\langle\frac1N\sum_{i=1}^N\big|\mathbf r_i(t_0+\Delta t)-\mathbf r_i(t_0)\big|^2\Big\rangle, \label{eq:msd}\\
D_{\rm eff}&=&\lim_{\Delta t\to\infty}\frac{\langle\Delta r^2(t)\rangle}{4t}, \nonumber
\end{eqnarray}
computed from the average over all particles, over time origins $t_0$ spaced by $0.1$ in the steady state ($t_0>750$), and over runs; the MSD of the obstacle and its long-time diffusion coefficient $D_{\rm obs}$ are defined in the same way. $D_{\rm eff}$ and $D_{\rm obs}$ are obtained from straight-line fits to the MSD for $50\le\Delta t\le200$, i.e.\ for lags of $5$--$20$ rotational relaxation times. For a free active Brownian particle without translational noise, $\langle\Delta r^2(t)\rangle=2v_0^2D_r^{-2}(D_r\Delta t-1+e^{-D_r\Delta t})$ and $D_{\rm eff}=v_0^2/(2D_r)$.}

\begin{figure*}[t]
\includegraphics[width=0.85\textwidth]{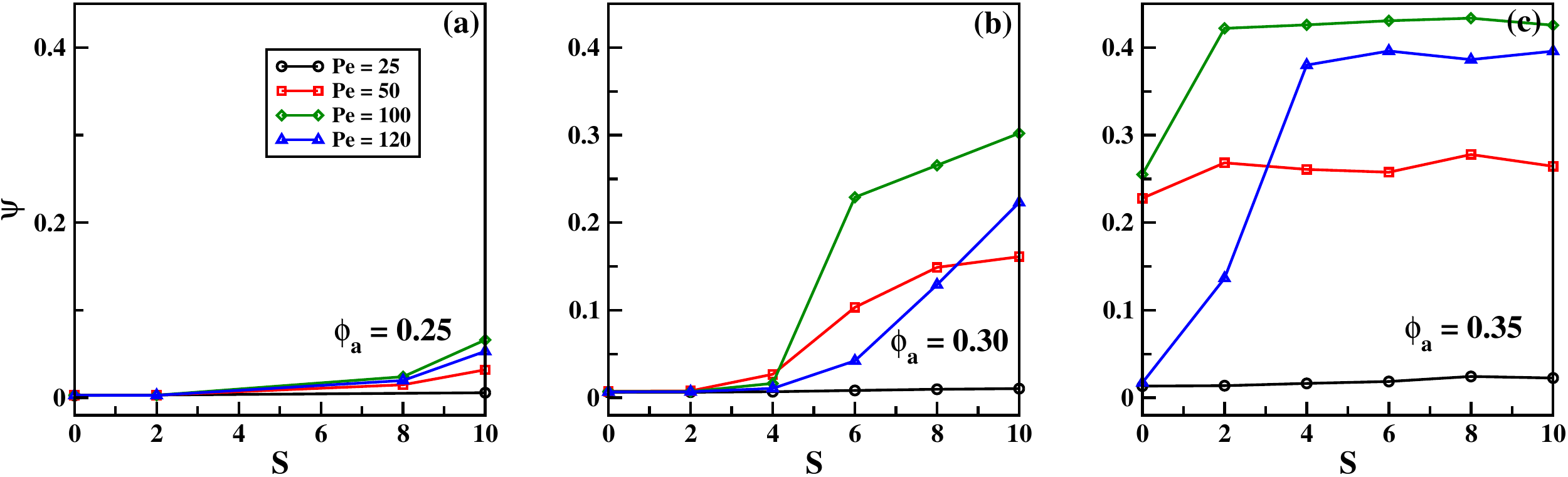}
\caption{{Steady-state order parameter $\psi$ versus the size $S$ of a fixed obstacle ($S=0$: no obstacle) for $\phi_a=0.25$, $0.30$ and $0.35$ and $\Pe=25$, $50$, $100$ and $120$; standard box.}}
\label{fig:size}
\end{figure*}
\section{Results}\label{sec:results}

{Results are averages over independent runs in the standard box (Table~\ref{tab:params}); steady-state quantities are averaged over $750<t\le1500$, and error bars are standard errors. The larger boxes are used for the finite-size analysis of Sec.~\ref{sec:tests}.}

\subsection{Phase separation with a fixed obstacle}\label{sec:phaseA}

We measure the local density of self-propelled particles in coarse-grained cells of side $\ell\approx12r_a$ and quantify phase separation through the probability distribution of the local packing fraction, $P(\phi_{\rm loc})$. A single peak indicates a homogeneous system. A second peak near $\phi_{\rm loc}\sim1$ signals coexistence of a dilute gas (low-$\phi_{\rm loc}$ peak) with dense clusters. We also use the order parameter $\psi$, the fraction of particles with at least five overlapping neighbours [Eq.~(\ref{eq:psi})], which is $\lesssim0.02$ in the homogeneous state and of order $0.1$--$0.5$ once a dense phase has formed.

\begin{figure*}[t]
\includegraphics[width=0.95\textwidth]{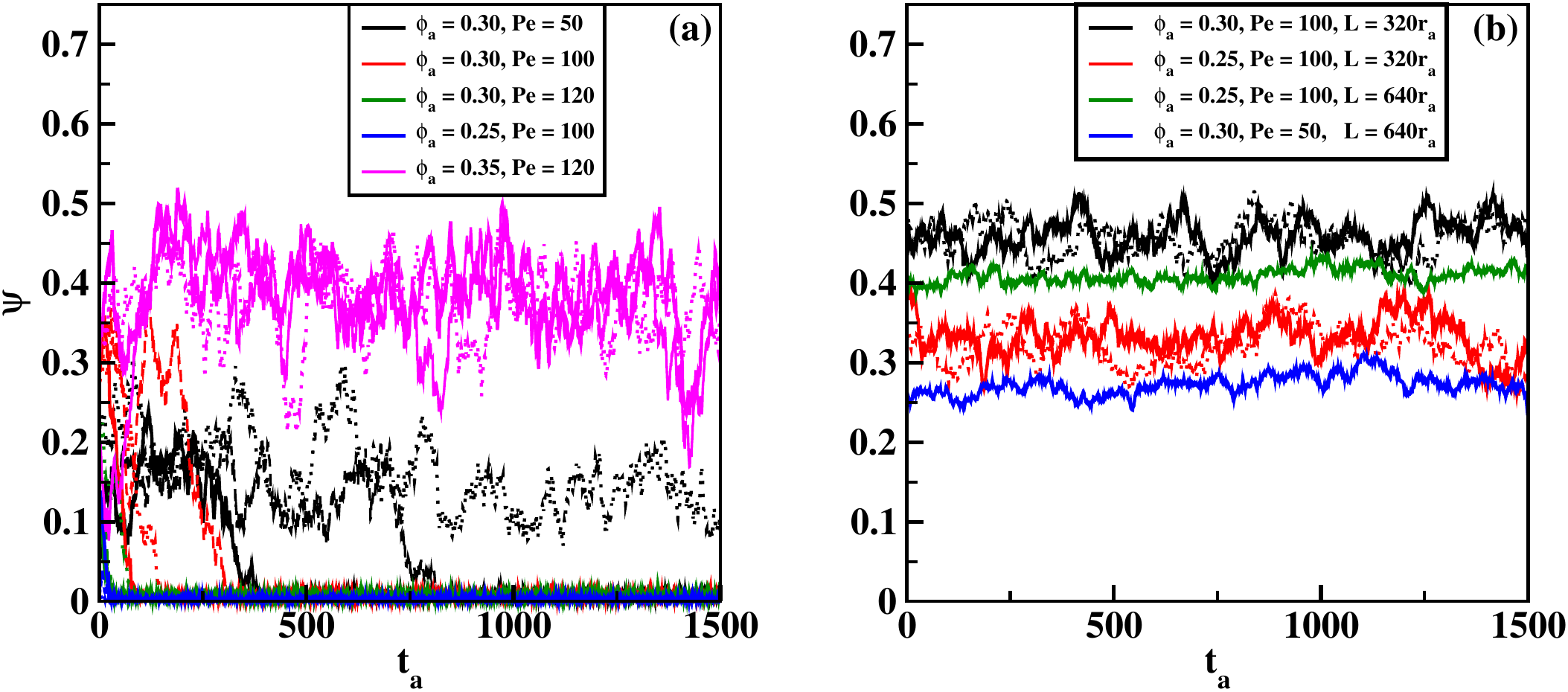}
\caption{{Removal of the obstacle. Each run starts from a configuration in which a fixed obstacle $S=10$ has induced phase separation; the obstacle is removed and the run continued with the same parameters. In both panels, the horizontal axis is $t_a$, the time elapsed after the removal of the obstacle. (a) Standard box, $L=160\,r_a$. (b) Larger boxes, $L=320\,r_a$ and $640\,r_a$. One line per run; colours as in the legends.}}
\label{fig:removal}
\end{figure*}

\begin{figure*}[t]
\centering

\includegraphics[width=0.95\textwidth]{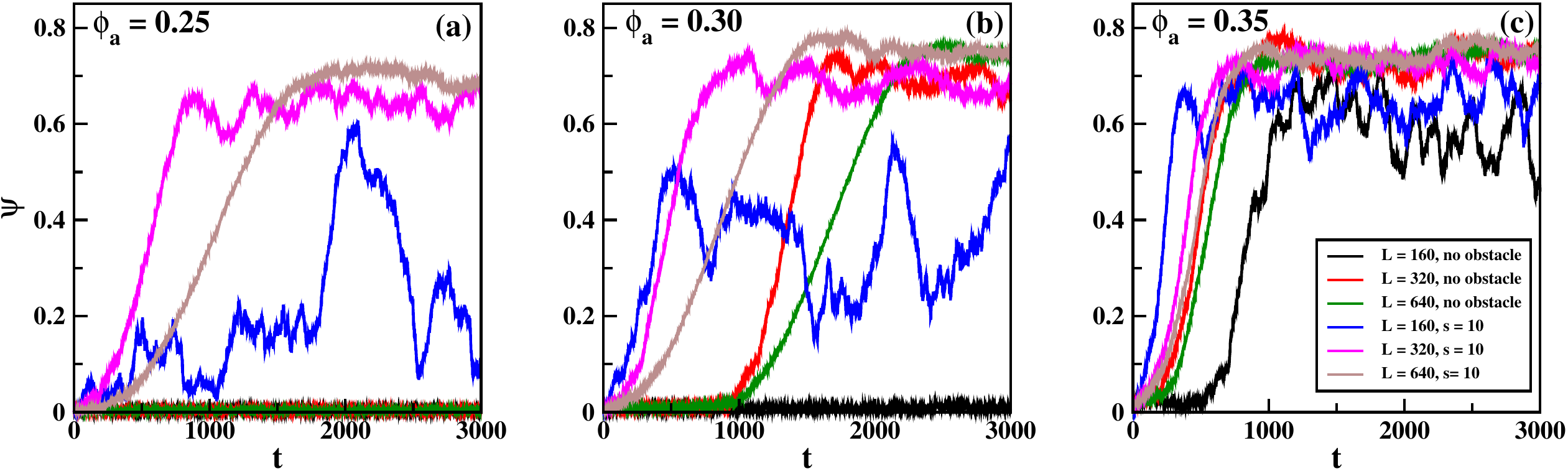}

\vspace{0.3cm}
\hspace*{0.8cm}
\includegraphics[width=0.95\textwidth]{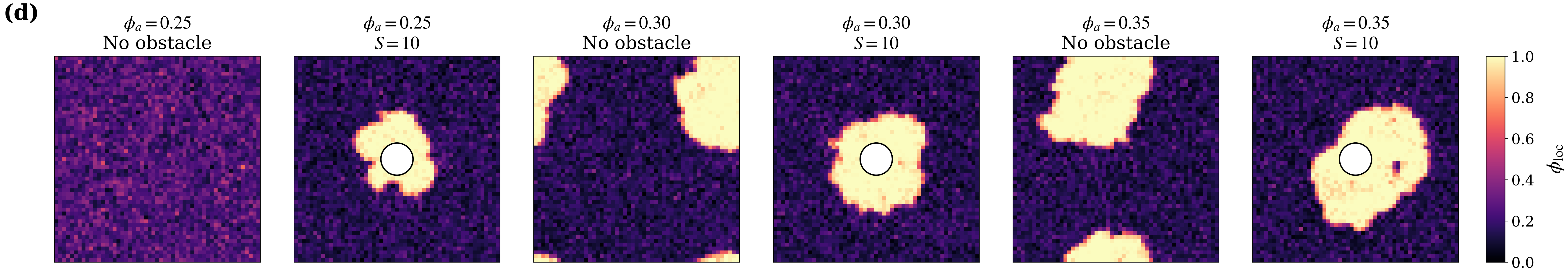}
\caption{{Finite-size analysis at $\Pe=100$, with a fixed obstacle $S=10$  and without an obstacle. (a)--(c) $\psi(t)$ for $\phi_a=0.25$, $0.30$ and $0.35$ in boxes of side $L=160\,r_a$ (black, blue), $320\,r_a$ (red, magenta) and $640\,r_a$ (green, brown). (d) Coarse-grained $\phi_{\rm loc}$ in the steady state in the $L=640\,r_a$ box at $\phi_a=0.25-0.35$; the obstacle is shown in white. All parameters other than $L$ are the same as in the standard box.}}

\label{fig:largebox}
\end{figure*}

{Fig.~\ref{fig:PA} shows $P(\phi_{\rm loc})$ for $\phi_a=0.30$, $0.35$ and $0.40$, for the clean system [Figs.~\ref{fig:PA}(a)--\ref{fig:PA}(c)] and for fixed obstacles of size $S=4$ [Figs.~\ref{fig:PA}(d)--\ref{fig:PA}(f)], $S=6$ [Figs.~\ref{fig:PA}(g)--\ref{fig:PA}(i)] and $S=10$ [Figs.~\ref{fig:PA}(j)--\ref{fig:PA}(l)]. In the clean system at $\phi_a=0.30$ [Fig.~\ref{fig:PA}(a)] the distribution is unimodal at all Peclet numbers. With an obstacle of size $S=10$ [Fig.~\ref{fig:PA}(j)] a dense peak at $\phi_{\rm loc}\approx0.9$--$1.0$ appears for $\Pe=50$, $100$ and $120$, and $\psi$ rises from below $0.01$ to $0.1$--$0.3$ [Fig.~\ref{fig:size}(b)]. An obstacle of size $S=6$ [Fig.~\ref{fig:PA}(g)] produces a clear second peak at $\Pe=100$ and a weaker one at $\Pe=50$ and $120$, whereas an obstacle of size $S=4$ [Fig.~\ref{fig:PA}(d)] leaves the system essentially homogeneous, with only a weak second peak at $\Pe=50$.}

{At $\phi_a=0.35$ [Figs.~\ref{fig:PA}(b, e, h, k)] the distributions with and without obstacle are similar for $\Pe\le100$, because the clean system phase separates there by itself. The difference appears at $\Pe=120$: the clean system remains homogeneous, whereas all three obstacle sizes produce a bimodal distribution ($\psi\approx0.4$) [Fig.~\ref{fig:size}(c)]. At $\phi_a=0.40$ [Figs.~\ref{fig:PA}(c, f, i and l)] the clean and obstacle systems are bimodal for $\Pe\ge50$ and their distributions coincide. At $\Pe=25$ the distributions are broad, with a tail toward $\phi_{\rm loc}\approx0.7$, but have no second maximum, and at $\Pe=10$ all distributions are unimodal, with or without obstacle.}

{The positions of the two peaks give the densities of the coexisting phases [Fig.~\ref{fig:phaseA}(a)]. They depend on $\Pe$ but not on the obstacle: the dense peak lies at $\phi_{\rm loc}\approx0.9$ at $\Pe=50$, $\approx1.0$ at $\Pe=100$ and $\approx1.04$ at $\Pe=120$, and the gas peak at $\phi_{\rm loc}\approx0.16$--$0.21$, for the clean system and all obstacle sizes alike. The obstacle therefore changes \emph{whether} the system phase separates at a given state point, but not the densities of the phases that coexist once it does.}

{Fig.~\ref{fig:phaseA}(b) summarises the state of the system in the $(\Pe,\phi_a)$ plane for $0.15\le\phi_a\le0.40$ and $S=10$. The obstacle extends the phase-separated region of the clean system toward lower packing fraction, to $\phi_a=0.30$ for $\Pe\ge50$, and, at $\phi_a=0.35$, toward higher Peclet number ($\Pe=120$), where the clean system remains homogeneous. At $\phi_a\le0.25$ the standard box is too small to hold a dense domain together with a gas at the coexisting density; in a larger box the obstacle induces phase separation also at $\phi_a=0.25$ (Sec.~\ref{sec:tests}).}

\subsection{Dependence on obstacle size}\label{sec:size}
{To find how large an obstacle must be to induce phase separation, we vary its size from $S=2$ to $10$ [Fig.~\ref{fig:size}]. An obstacle of size $S=2$ has no measurable effect at $\phi_a=0.25$ and $0.30$. At $\phi_a=0.30$ the effect sets in between $S=4$ and $S=6$ for $\Pe=50$ and $100$, and between $S=6$ and $S=8$ for $\Pe=120$; for larger obstacles $\psi$ continues to increase slowly with $S$. Close to the phase boundary of the clean system a smaller obstacle suffices: at $\phi_a=0.35$, $\Pe=100$ already an obstacle of size $S=2$ leads to full phase separation ($\psi\approx0.42$ for every $S\ge2$), and at $\Pe=120$ an obstacle of size $S=4$ does. Once the system phase separates, the dependence  on $S$ becomes comparatively weak, particularly at higher packing fractions. At low activity, $\Pe\le25$, obstacles of all sizes leave the system homogeneous. The minimal obstacle size needed to induce phase separation therefore decreases as the state point approaches the phase boundary of the clean system, as expected for a nucleation site: a larger obstacle supplies a larger pre-formed cluster of blocked particles (Sec.~\ref{sec:tests}).}

\subsection{Removal of the obstacle and finite-size effects}\label{sec:tests}

{Two questions decide how these observations should be interpreted. Does the dense phase need the obstacle to survive, or only to form? And is the dense region induced by the obstacle a bulk phase, or a layer of particles bound to the obstacle surface? We address the first by removing the obstacle from phase-separated configurations [Fig.~\ref{fig:removal}], and the second by repeating key state points in boxes of side $L=320\,r_a$ and $640\,r_a$ with otherwise identical parameters [Fig.~\ref{fig:largebox}]. Unless stated otherwise, $\Pe=100$ and $S=10$.}

\begin{figure*}[t]
\includegraphics[width=0.95\textwidth]{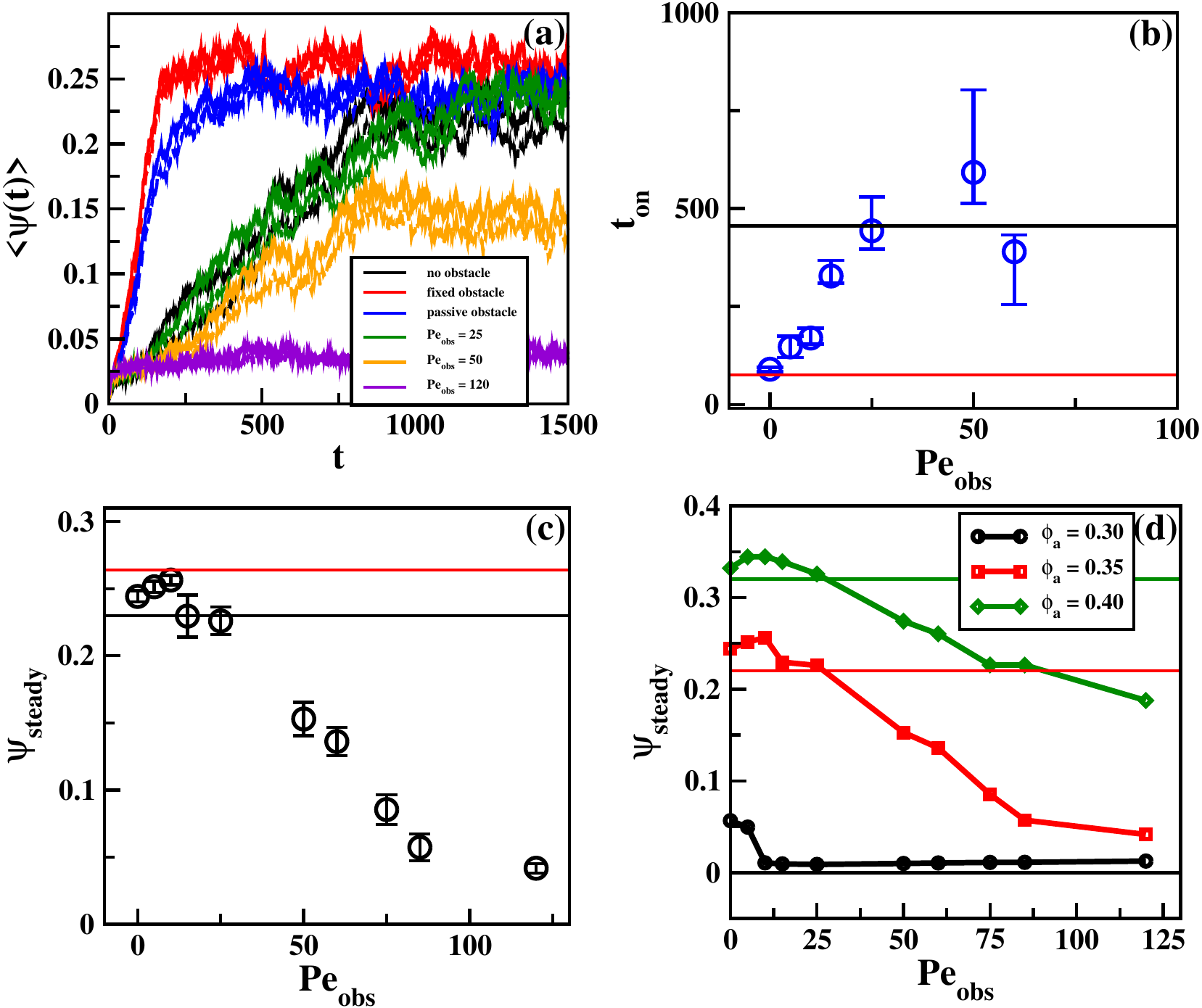}
\caption{(Color online) Approach to the steady state at $\phi_a=0.35$, $\Pe=50$, for an obstacle of size $S=10$. (a) $\psi(t)$, averaged over independent runs, for the clean system (black), a fixed obstacle (red), a passive mobile obstacle (blue) and active obstacles with $\Pe_{\rm obs}=25$, $50$ and $120$ (green, orange, purple). (b) Onset of phase separation: median onset time $t_{\rm on}$ with standard error bars, the first time at which $\psi>0.1$, versus $\Pe_{\rm obs}$. The $t_{\rm on}$ is obtained by averaging the onset time over two independent observations as shown in (a).  Horizontal lines: system with fixed obstacle (red) and no obstacle (black).  (c) Steady-state $\psi$, with standard error bars. The two  lines red  and black (Horizontal solid line) show the value of steady state  order parameter for fixed and no obstacle. (d)  Steady-state order parameter $\psi$ versus the obstacle Peclet number $\Pe_{\rm obs}$ at $\Pe=50$, $S=10$, for $\phi_a=0.30$, $0.35$ and $0.40$. Horizontal lines: clean system   at the same $\phi_a$. 
}
\label{fig:psiobs}
\end{figure*}

{\emph{Removal of the obstacle:} A heterogeneous nucleation site is needed to form the dense phase, but not to maintain it, provided the phase-separated state is stable. We take a configuration in which the obstacle has induced phase separation, remove the obstacle and continue the run with the same parameters. In the larger boxes the dense phase survives the removal in every case, at $\phi_a=0.25$ and $0.30$ [Fig.~\ref{fig:removal}(b)]: $\psi$ remains unchanged or even grows, and roughly $40$--$50\%$ of the particles stay in a single dense cluster. The same holds in the standard box at $\phi_a=0.35$, $\Pe=120$ [Fig.~\ref{fig:removal}(a)], a state point at which the clean system started from a homogeneous configuration remains homogeneous. The phase-separated state is therefore stable without the obstacle, and the homogeneous state of the clean system at these state points is metastable. In the standard box at $\phi_a\le0.30$, in contrast, the dense phase dissolves once the obstacle is removed, and the system returns to the homogeneous state of the clean system. This is a finite-size effect, discussed next.}

{\emph{Finite-size effects:} With the obstacle, the fraction of particles in the dense phase grows with the box size at every packing fraction [Figs.~\ref{fig:largebox}(a)--\ref{fig:largebox}(c)]; at $\phi_a=0.30$, for example, $\psi$ increases from about $0.3-0.5$ in the standard box to $0.6$ and $0.7$ in the larger boxes. 

In the standard box, by contrast, a dense domain at the coexisting density would hold a large share of the particles and deplete the gas below its coexistence value. The dense region there fluctuates strongly and dissolves once the obstacle is removed: in such a small system the obstacle, which holds a layer of particles in place, also stabilises the dense phase.}

{The larger boxes show the obstacle-induced phase separation most clearly at $\phi_a=0.25$. In the largest box, the obstacle system develops a single dense domain around the obstacle  [Fig.~\ref{fig:largebox}(d)], while the clean system remains homogeneous; shown in Supplemental \href{https://drive.google.com/file/d/1E52fMtP-xsZQtN7fk8UOAEXmi3hA8Qzb/view?usp=drive_link}{Movie~S2}~\cite{SM}. At $\phi_a=0.30$, the clean system generally remains homogeneous, but in the largest box it can also phase separate spontaneously, and it then reaches the same state as the obstacle system [dashed green line in Fig.~\ref{fig:largebox}(b)], as expected for a metastable homogeneous state; with the obstacle, phase separation always occurs. At $\phi_a=0.30$, $\Pe=50$ the obstacle likewise induces a larger dense phase in the largest box than in the standard box, while the clean system remains homogeneous. At $\phi_a=0.35$ both systems phase separate in the larger boxes and reach the same state, in agreement with the observation that the obstacle does not change the coexisting phases.}

{\emph{Interpretation:} A single fixed obstacle thus induces phase separation of the whole system at state points where the clean system remains homogeneous, and the induced dense region is a bulk phase. The obstacle moves the phase boundary to lower $\phi_a$ (to $\phi_a=0.25$ at $\Pe=100$) and, at $\phi_a=0.35$, to higher $\Pe$. The removal tests show how it does so: the phase-separated state is stable without the obstacle and the homogeneous clean state is metastable, so that the obstacle acts as a heterogeneous nucleation site\cite{song2026active}. In small systems it in addition stabilises the dense phase against depletion of the gas.  The two supplemental movies illustrate both cases (Appendix~\ref{app:movies}, Fig.~\ref{fig:moviestills}): in \href{https://drive.google.com/file/d/1E52fMtP-xsZQtN7fk8UOAEXmi3hA8Qzb/view?usp=drive_link}{Movie~S2} the obstacle drives phase separation where the clean system stays homogeneous, and in \href{https://drive.google.com/file/d/1qxy1a99T5V2uTtS-n6Uhrz2WYaqxY8Ja/view?usp=drive_link}{Movie~S1}, at a state point where the clean system phase separates by itself, the obstacle advances the onset and both systems end in the same state. We have not measured nucleation barriers or rates; the removal tests place the bimodal of the clean system at $\phi_a\le0.25$ for $\Pe=100$ and $\phi_a\le0.30$ for $\Pe=50$.}

\subsection{A simple criterion for obstacle-induced phase separation}\label{sec:criterion}

{\emph{Flux balance:} The dependence on $\phi_a$, $\Pe$ and $S$ found above can be rationalised by a balance between the particles that arrive at the obstacle and those that leave it. A particle that hits the obstacle is held there by its own propulsion. Particles arrive per unit length of the obstacle surface at the rate $j_{\rm in}\simeq\rho v_0/\pi$, with $\rho=\phi_a/(\pi r_a^2)$ the number density. A trapped particle leaves in two ways: by rotating its orientation away from the obstacle, at a rate $\sim D_r$, or by sliding along the curved surface and off it, at a rate $\sim v_0/r_o$. A layer of particles builds up, and can act as the seed of a dense phase, if the number of trapped particles per unit length, $j_{\rm in}/(D_r+v_0/r_o)$, exceeds that of a close-packed row, $1/(2r_a)$. In terms of the control parameters this condition reads (Appendix~\ref{app:flux})
\begin{equation}
c\,\phi_a\gtrsim\frac{1}{\Pe}+\frac{1}{S},\qquad c=\frac{2}{\pi^2}, \label{eq:crit1}
\end{equation}
so that both escape routes must be blocked: a high Peclet number suppresses escape by rotation, a large obstacle suppresses escape by sliding, and a high packing fraction supplies particles faster than the remaining escape removes them. The estimate fixes the form of the criterion, but not its constants of order one, which we determine from the simulations.}

{\emph{Comparison with the simulations:} We test the criterion against the obstacle state points of the standard box at which the clean system remains homogeneous, the only ones at which the obstacle can make a difference, counting a state point as phase separated if $\psi>0.1$ . With the estimated constant, Eq.~(\ref{eq:crit1}) does not predict phase separation anywhere in our parameter range, and fitting $c$ does not improve it. Two generalisations are needed. First, the weight of the rotational escape must be increased, $c\phi_a>b/\Pe+1/S$ with $b\gg1$: a particle pressed against a curved surface need not turn around to leave, since a small rotation is enough for it to start sliding, so rotation and sliding act together. Second, only the particles in excess of a background density $\phi_g$ can accumulate:
\begin{equation}
a\,(\phi_a-\phi_g)\gtrsim\frac{b}{\Pe}+\frac{1}{S},\qquad a\approx3.3,\quad b\approx16,\quad\phi_g\approx0.17. \label{eq:crit3}
\end{equation}
The offset $\phi_g$ was not imposed, but it falls within the range of gas densities of the coexisting phases (Sec.~\ref{sec:phaseA}). This is what the nucleation picture of Sec.~\ref{sec:tests} requires: a cluster formed at the obstacle can grow only if the surrounding gas is denser than the gas with which the dense phase coexists. With these three constants Eq.~(\ref{eq:crit3}) is shown in Fig.~\ref{fig:phaseA}(b) for $S=10$ and it matches well with the numerical simulations data points.}

\subsection{Mobile and active obstacles}\label{sec:mobile}

{We now let the obstacle move, either passively, pushed by the particles (Case II, $\Pe_{\rm obs}=0$), or with its own self-propulsion (Case III). We fix $\Pe=50$ and $S=10$ and vary $\Pe_{\rm obs}$ from $0$ to $120$ [Eq.~(\ref{eq:pe}); the obstacle speed is $v_o=\Pe_{\rm obs}D_r r_o$, so $\Pe_{\rm obs}=5$ corresponds to the self-propulsion speed of the particles]. The obstacle mobility is $\mu_o=\mu/S$ (Sec.~\ref{sec:model}).}

\begin{figure*}[t]
\includegraphics[width=0.95\textwidth]{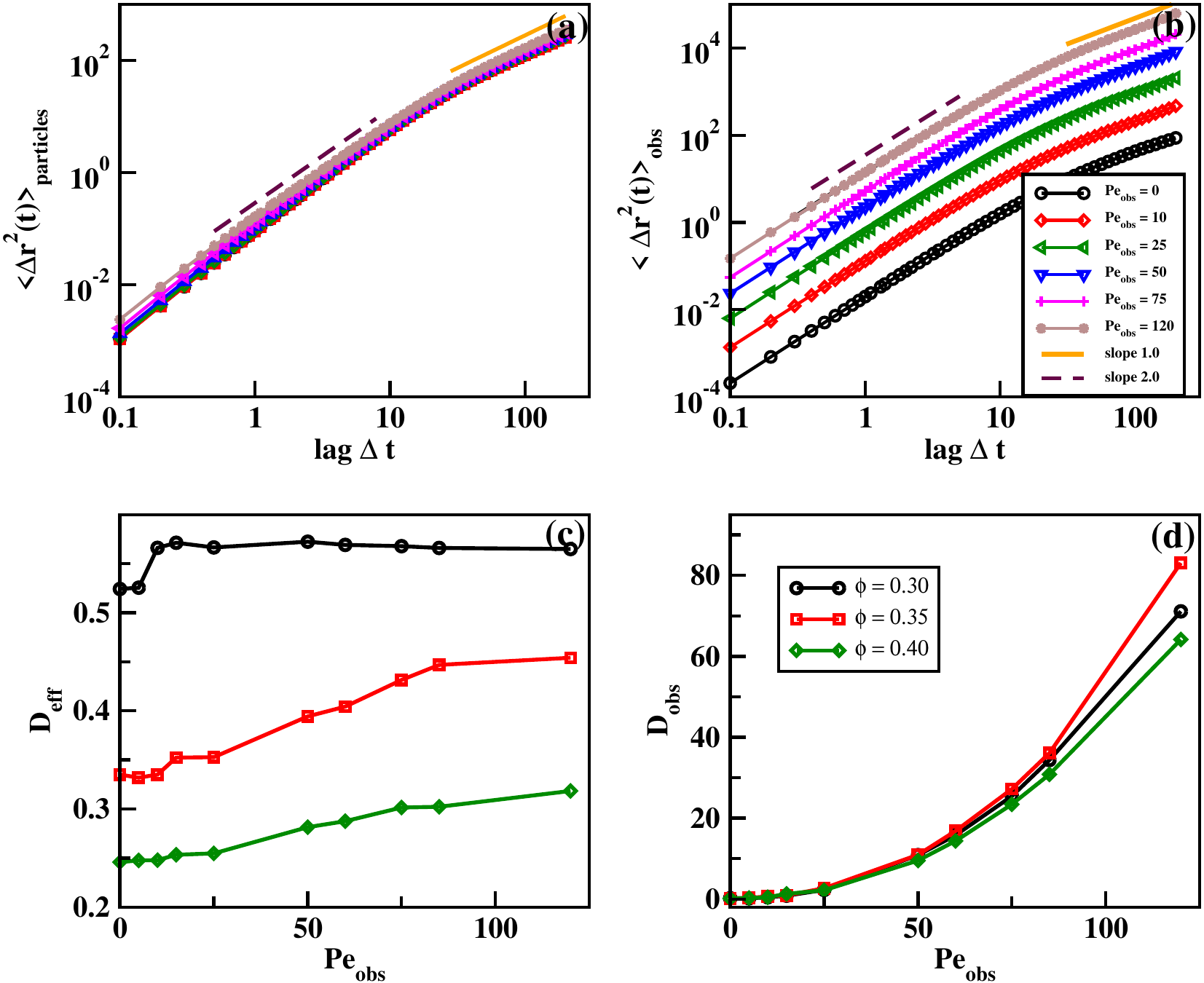}
\caption{{(a-b) Mean-squared displacement of active particles and that of obstacles  at $\Pe=50$, $S=10$,  $\phi_a=0.35$ for different  $\Pe_{\rm obs}$.  (c) Long-time diffusion coefficient $D_{\rm eff}$ of the active particles and (d) $D_{\rm obs}$ of the obstacle versus $\Pe_{\rm obs}$ for $\phi_a=0.30$, $0.35$ and $0.40$.}}
\label{fig:msd}
\end{figure*}

{Fig.~\ref{fig:psiobs} shows the approach to the steady state at $\phi_a=0.35$, where the clean system phase separates by itself. \\\emph{Steady state:} A passive or slowly moving obstacle ($\Pe_{\rm obs}\le10$) behaves almost like a fixed one: the system always phase separates and reaches nearly the same $\psi\approx0.25$ [Fig.~\ref{fig:psiobs}(c)]. Without an obstacle, phase separation requires a spontaneous nucleation event, which at this state point does not always occur; the runs that phase separate reach the same $\psi$ as with the obstacle [dashed line in Fig.~\ref{fig:psiobs}(c)], and the average over all runs is somewhat lower. As the obstacle becomes more active, $\psi$ decreases: it is close to the clean value for $\Pe_{\rm obs}=15$--$25$ and falls well below it for $\Pe_{\rm obs}\ge50$, to $\psi\approx0.04$ at $\Pe_{\rm obs}=120$, where the system no longer phase separates. A fast active obstacle therefore does not merely fail to promote phase separation; it suppresses it below the level of the clean system.}

{\emph{Onset:} The time $t_{\rm on}$ at which $\psi$ first exceeds $0.1$ shows the kinetic role of the obstacle [Fig.~\ref{fig:psiobs}(b)]. With a fixed obstacle phase separation sets in about six times earlier than without ($t_{\rm on}\approx80$ against $\approx460$): a dense domain grows at the obstacle surface from the start, whereas the clean system has to wait until a dense domain nucleates on its own, as Supplemental \href{https://claude.ai/artifact/CYSMu6TeGVLhhno4UUCxhJ\#movie-s1}{Movie~S1}~\cite{SM} shows; thereafter both systems reach the same state. A passive obstacle is almost as effective as a fixed one. The onset is delayed steadily as the obstacle becomes more active and reaches the clean value at $\Pe_{\rm obs}\approx25$; for faster obstacles the onset is comparable to that of the clean system, or phase separation does not occur at all.}

{\emph{Mechanism:} This ordering is consistent with the picture of the obstacle as a nucleation site (Sec.~\ref{sec:tests}): a slow obstacle stays in place long enough for a cluster to build up at its surface. A fast obstacle instead ploughs through the system. Its propulsion force, $v_o/\mu_o=S\,\Pe_{\rm obs}D_rr_o/\mu$, is $S^2\Pe_{\rm obs}/\Pe$ times that of a particle, two orders of magnitude larger at $\Pe_{\rm obs}=120$, so it pushes through the clusters it meets and, presumably, breaks them up; it still moves at about a third of its free speed, several times faster than the particles. At $\phi_a=0.40$ the same pattern appears in weaker form: for $\Pe_{\rm obs}\le25$ the steady state is that of the fixed obstacle and of the clean system ($\psi\approx0.34$), and for $\Pe_{\rm obs}\ge50$ the order parameter decreases steadily, to $\psi\approx0.19$ at $\Pe_{\rm obs}=120$, although the system still phase separates.}

{Fig.~\ref{fig:psiobs}(d) shows the steady-state $\psi$ versus $\Pe_{\rm obs}$ at three packing fractions. At $\phi_a=0.30$, where the clean system remains homogeneous and a fixed obstacle induces phase separation, a passive or slowly moving obstacle ($\Pe_{\rm obs}\le5$) binds only a small cluster ($\psi\approx0.05$), and a faster one leaves the system homogeneous, as without obstacle. A mobile obstacle is therefore a much weaker inducer of phase separation than a fixed one, and an obstacle that moves faster than the particles does not induce it at all. At $\phi_a=0.35$ and $0.40$, where the clean system phase separates, $\psi$ is close to the fixed-obstacle value for $\Pe_{\rm obs}\le10$ and decreases for larger $\Pe_{\rm obs}$, falling clearly below the clean value for $\Pe_{\rm obs}\ge50$. The activity of the obstacle thus has two effects: a slow obstacle promotes phase separation, more weakly than a fixed one, while a fast obstacle opposes it.}

\subsection{Mean-squared displacement}\label{sec:msd}

{Fig.~\ref{fig:msd}(a-b) shows the MSD, Eq.~(\ref{eq:msd}), of the active particles and of the obstacle for different  $Pe_{\rm obs}$. For the particles, the MSD crosses over from ballistic growth, $\mathrm{MSD}\approx v_{\rm eff}^2\Delta t^2$, at short times to diffusive growth beyond a few rotational relaxation times, $\Delta t\gtrsim D_r^{-1}=10$. The Fig.~\ref{fig:msd}(c,d) shows the $D_{\rm eff}$ of active particles and $D_{\rm obs}$ with respect to $Pe_{\rm obs}$ for three different packing fractions. With a passive obstacle the long-time diffusion coefficient of particles decreases from $D_{\rm eff}\approx0.5$ at $\phi_a=0.30$ to $\approx0.25$ at $\phi_a=0.40$, well below the free value $v_0^2/(2D_r)=1.25$. A single obstacle affects the particle-averaged MSD only through its effect on the bulk state.  A fast obstacle suppresses the dense phase, $D_{\rm eff}$ rises, at $\phi_a=0.35$ from $0.33$ for a slow obstacle to $0.45$ at $\Pe_{\rm obs}=120$. }

{The obstacle itself diffuses much more slowly than the particles at small $\Pe_{\rm obs}$ and increasingly fast as its activity grows: $D_{\rm obs}$ increases by more than two orders of magnitude, from $\approx0.1$--$0.2$ for the passive obstacle to $\approx60$--$80$ at $\Pe_{\rm obs}=120$, nearly independently of the packing fraction [Fig.~\ref{fig:msd}(d)]. This is still far below the value $v_o^2/(2D_r)=720$ of a free active obstacle of the same speed: the large obstacle is strongly hindered by the particles that it pushes in front of it. }

\section{Conclusion}\label{sec:conclusion}

{We have studied how a single obstacle modifies motility-induced phase separation in a two-dimensional system of active Brownian particles, using ensembles of simulations complemented by a finite-size analysis in larger systems.}

{A fixed obstacle enhances phase separation. It induces coexistence between a dilute gas and a dense phase at state points where the clean system remains homogeneous: at $\phi_a=0.30$ for $\Pe\ge50$, at $\phi_a=0.35$ for $\Pe=120$, and in larger systems also at $\phi_a=0.25$. The phase boundary thus moves to lower packing fraction and to higher P\'eclet number. The induced dense region is a bulk phase:  the coexisting densities are the same with and without the obstacle. }

{Removing the obstacle from an obstacle-induced phase-separated state shows how the obstacle acts. In systems large enough to hold a dense domain together with its coexisting gas, the dense phase survives without the obstacle: the phase-separated state is stable, the homogeneous clean state is metastable, and the obstacle is a heterogeneous nucleation site, as illustrated by Supplemental \href{https://drive.google.com/file/d/1qxy1a99T5V2uTtS-n6Uhrz2WYaqxY8Ja/view?usp=drive_link}{Movies~S1} and \href{https://drive.google.com/file/d/1E52fMtP-xsZQtN7fk8UOAEXmi3hA8Qzb/view?usp=drive_link}{S2}~\cite{SM} (Appendix~\ref{app:movies}). Consistently, the clean system close to its phase boundary can also phase separate spontaneously, and it then reaches the same state as the obstacle system.} 

{The conditions under which the obstacle acts are captured by a simple flux balance: particles arriving at the obstacle are held there by their own propulsion and leave by rotating away or by sliding off its curved surface, and a seed forms when arrivals win. In the form $a(\phi_a-\phi_g)\gtrsim b/\Pe+1/S$, with $\phi_g$ close to the gas density of the coexisting phases, this criterion reproduces the phase boundary observed from numerical simulations.
 It explains why a minimal obstacle size is needed, why no obstacle helps at low activity, and why the obstacle cannot induce phase separation below the gas density of the coexisting phases.} 

{A mobile obstacle, whose mobility $\mu_o=\mu/S$ decreases with its size, is a much weaker inducer of phase separation than a fixed one, and its activity decides whether it promotes or opposes phase separation. Where the clean system remains homogeneous, a passive or slowly moving obstacle binds only a small cluster, and a faster one has no effect. Where the clean system phase separates by itself, a passive obstacle advances the onset of phase separation almost as much as a fixed one and reaches nearly the same steady state. The onset is delayed as the obstacle becomes more active, and an obstacle much faster than the particles suppresses the dense phase below the level of the clean system: driven by a propulsion force two orders of magnitude larger than that of a particle, it ploughs through the clusters it meets.}\\ 
 { The mean-squared displacement shows that the particles' long-time diffusion coefficient follows the bulk state, increasing as a fast obstacle suppresses the dense phase, while the obstacle's own diffusion coefficient grows by more than two orders of magnitude with its activity, but remains far below that of a free active obstacle of the same speed.}\\
 Our findings open up interesting possibilities for investigating active matter in complex environments with multiple obstacles, spatial disorder, and heterogeneous obstacle motilities. These results may be relevant to experimental systems such as bacterial suspensions and active colloids moving through crowded or structured environments, where inclusions could serve as a means to regulate particle accumulation, phase separation, and collective transport. This could provide a route towards controlling the spatial organisation and collective behaviour of active materials through suitably designed environmental heterogeneities.

\section*{Author Contributions}

\textbf{Mohit Anand Madhesia:} Writing -- original draft, Conceptualization, Methodology, Software, Formal analysis, Investigation, Data curation, Visualization, Validation, Discussion, and interpretation of results.

\textbf{Shambhavi Dikshit:} Initializing the project, Conceptualization, Methodology, Investigation.  Writing first draft. Discussion, and interpretation of results.

\textbf{Divya Kushwaha:} Validation, Discussion and interpretation of results.

\textbf{Shradha Mishra:} Supervision, Project administration, Funding acquisition, Writing -- review \& editing.

\begin{center}
\section*{Conflict of interest}
\end{center}
There are no conflicts of interest to declare.

\section*{Acknowledgment}
 M A M, S D, D K, and S M thank PARAM Shivay for the computational facility under the National Supercomputing Mission, Government of India, at the Indian Institute of Technology (BHU) Varanasi and also the IIT (BHU) Varanasi computational facility. The support and the resources provided by PARAM Rudra 20PF HPC Facility under the National Supercomputing Mission, Government of India, are gratefully acknowledged by all authors. D K acknowledges financial support from UGC, India. S M thanks DST, SERB (INDIA), Project No.: CRG/2021/006945, MTR/2021/000438, and ANRF grant numbered ANRF/ARG/2025/008220/PS for financial support. 

 \section*{Use of Artificial Intelligence}
 The authors acknowledge the use of Claude Pro version to optimize the original code, reproduce some of the preliminary results, and cross-validate these results against those obtained using the original code. Claude Pro was also used to assist with editing and improving the text at various places in the manuscript. The authors take full responsibility for the accuracy, validity, and presentation of all results and the contents of the manuscript.

\begin{figure*}[t]
\includegraphics[width=0.9\textwidth]{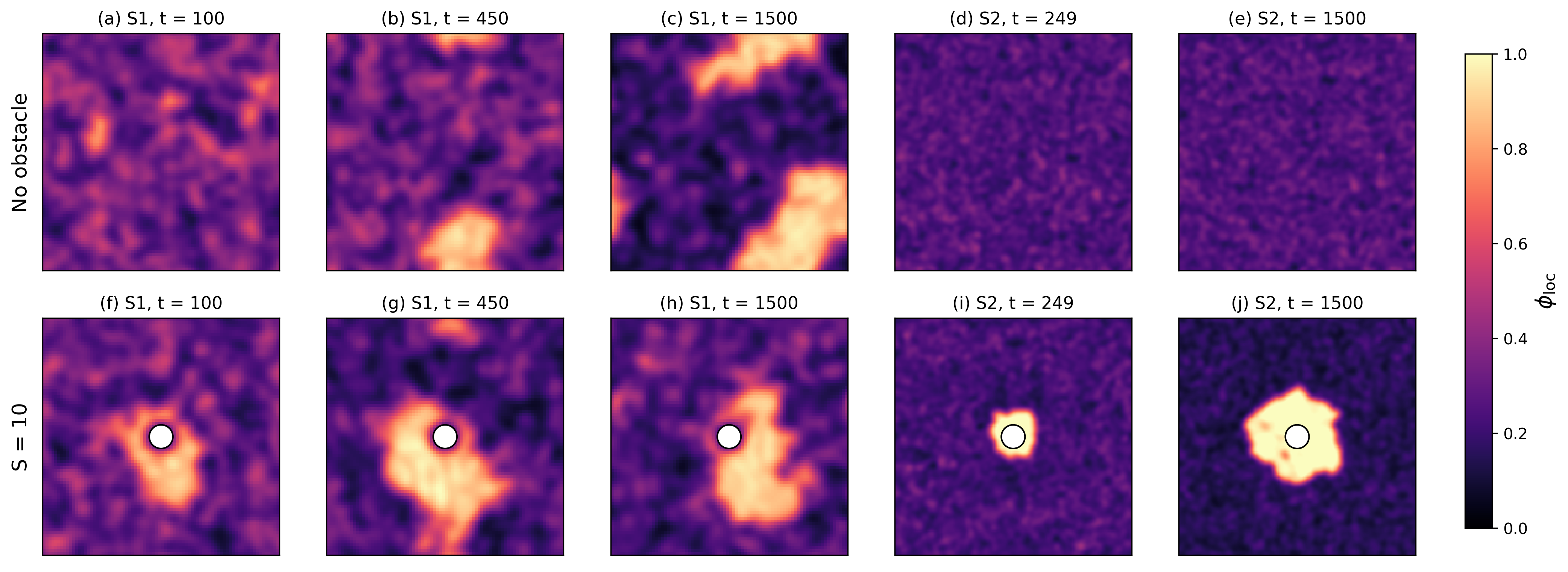}
\caption{{Frames of the supplemental movies: local packing fraction without obstacle (top) and with a fixed obstacle $S=10$ (bottom, obstacle in white). Columns 1--3: \href{https://drive.google.com/file/d/1qxy1a99T5V2uTtS-n6Uhrz2WYaqxY8Ja/view?usp=drive_link}{Movie S1} ($\phi_a=0.35$, $\Pe=50$, $L=160\,r_a$) at $t=100$, $450$ and $1500$; the obstacle has seeded a dense domain by $t=100$, whereas the clean system has just nucleated one at $t=450$, and at $t=1500$ both contain one dense domain (on the left it wraps across the periodic boundaries). Columns 4--5: \href{https://drive.google.com/file/d/1E52fMtP-xsZQtN7fk8UOAEXmi3hA8Qzb/view?usp=drive_link}{Movie S2} ($\phi_a=0.25$, $\Pe=100$, $L=640\,r_a$) at $t=249$ and $1500$; only the system with the obstacle phase separates.}}
\label{fig:moviestills}
\end{figure*}
\section{Flux balance at the obstacle}\label{app:flux}

This appendix derives the threshold criterion of Sec.~\ref{sec:criterion}, Eq.~(\ref{eq:crit1}), and explains how its generalisation, Eq.~(\ref{eq:crit3}), follows from it. The estimate treats the particles near the obstacle as independent: it neglects collisions in the gas and assumes that particles arriving at the obstacle have uniformly distributed orientations. It is meant to give the form of the criterion and the role of each control parameter, not its numerical constants.

\emph{Arrival:} Consider a short piece of the obstacle surface. In the surrounding gas the particles have number density $\rho=\phi_a/(\pi r_a^2)$ and orientations $\mathbf{n}=(\cos\theta,\sin\theta)$ distributed uniformly in $\theta$, where $\theta$ is measured from the inward normal of the surface. A particle with orientation $\theta$ approaches the surface with velocity $v_0\cos\theta$, and only particles with $\cos\theta>0$ move towards it. The number of particles that hit a unit length of the surface per unit time is therefore
\begin{equation}
j_{\rm in}=\rho\int_{-\pi/2}^{\pi/2}\frac{d\theta}{2\pi}\,v_0\cos\theta=\frac{\rho v_0}{\pi}. \label{eq:app_jin}
\end{equation}

\emph{Trapping and escape:} Once at the surface, a particle keeps pushing against it as long as its orientation points into the obstacle, $\cos\theta>0$; the repulsion stops it, so its own propulsion holds it at the surface. It leaves in two ways.
(i) \emph{Rotation.} The orientation diffuses, $\langle\Delta\theta^2\rangle=2D_rt$, and turns away from the surface after a time of order $1/D_r$. The rate of this escape is $\sim D_r$.
(ii) \emph{Sliding.} Unless the orientation points exactly along the normal, the tangential part of the propulsion, $v_0\sin\theta$, moves the particle along the surface. On a disc of radius $r_o$ the surface curves away from this direction of motion, and the particle leaves it after travelling a distance of order $r_o$, i.e.\ after a time of order $r_o/v_0$. The rate of this escape is $\sim v_0/r_o$. It vanishes for a flat wall, $r_o\to\infty$, at which active particles are known to accumulate.
The two escape routes act in parallel, so their rates add, and a particle stays at the surface for a mean time $1/k_{\rm out}$ with
\begin{equation}
k_{\rm out}\simeq D_r+\frac{v_0}{r_o}. \label{eq:app_kout}
\end{equation}

\emph{Steady state:} The number $n$ of trapped particles per unit length of the surface changes as $dn/dt=j_{\rm in}-k_{\rm out}n$. In the steady state
\begin{equation}
n=\frac{j_{\rm in}}{k_{\rm out}}=\frac{\rho v_0/\pi}{D_r+v_0/r_o}. \label{eq:app_n}
\end{equation}

\emph{Seed condition:} When $n$ is small, the trapped particles are isolated and come and go independently. When $n$ reaches the number of a close-packed row of discs of diameter $2r_a$, $1/(2r_a)$, the trapped particles block each other: a particle inside the row cannot slide off, and particles arriving behind the row are held by it. The layer then acts as the seed of a dense phase. The condition $n\gtrsim1/(2r_a)$ reads, with $\rho=\phi_a/(\pi r_a^2)$,
\begin{equation}
\frac{\phi_a v_0}{\pi^2r_a^2\,(D_r+v_0/r_o)}\gtrsim\frac{1}{2r_a}
\quad\Longleftrightarrow\quad
\frac{2}{\pi^2}\,\phi_a\,\frac{v_0}{r_a}\gtrsim D_r+\frac{v_0}{r_o}. \label{eq:app_seed}
\end{equation}
Dividing by $v_0/r_a$ and using $\Pe=v_0/(D_rr_a)$ and $S=r_o/r_a$ gives Eq.~(\ref{eq:crit1}),
\begin{equation}
c\,\phi_a\gtrsim\frac{1}{\Pe}+\frac{1}{S},\qquad c=\frac{2}{\pi^2}\approx0.20.
\end{equation}
Each term compares an escape rate with the rate $v_0/r_a$ at which a particle moves by its own radius: $1/\Pe=D_rr_a/v_0$ measures the escape by rotation and $1/S=r_a/r_o$ the escape by sliding, while the left-hand side measures the supply of particles. Phase separation is induced only if the supply exceeds both losses together. This has three consequences, which the simulations show (Secs.~\ref{sec:phaseA} and \ref{sec:size}): a minimal activity is needed, $c\phi_a>1/\Pe$, below which no obstacle helps; above it, a minimal obstacle size is needed,
\begin{equation}
S>S^*=\left(c\,\phi_a-\frac{1}{\Pe}\right)^{-1}, \label{eq:app_Sstar}
\end{equation}
which decreases with increasing $\phi_a$ and $\Pe$; and a larger obstacle cannot compensate for too small an activity or packing fraction, since the sliding term vanishes but the rotation term remains.

\emph{Limits of the estimate:} With $c=2/\pi^2$, Eq.~(\ref{eq:crit1}) requires $\phi_a\gtrsim0.54$ at $\Pe=100$ and $S=10$, well above the packing fractions at which the obstacle induces phase separation in the simulations ($\phi_a\approx0.25$--$0.30$); in our parameter range it predicts no phase separation at all . The constants of order one in the estimate are therefore not reliable, and two physical effects that it neglects change the form of the criterion:
(i) \emph{Rotation and sliding are coupled.} A particle pressed against a curved surface does not need to turn around to leave: once its orientation has turned by a small angle $\delta\theta$, the tangential propulsion starts it sliding. This takes a time of order $\delta\theta^2/D_r$ rather than $1/D_r$, so that the rotational escape rate is enhanced to $bD_r$ with $b\sim1/\delta\theta^2\gg1$. 
(ii) \emph{Only the excess over the gas density accumulates.} A layer at the obstacle can grow into a dense phase only if the surrounding gas is denser than the gas with which the dense phase coexists; otherwise particles are released into the gas as fast as they arrive. The supply term $\phi_a$ is then replaced by the excess $\phi_a-\phi_g$, which gives Eq.~(\ref{eq:crit3}),
\begin{equation}
a\,(\phi_a-\phi_g)\gtrsim\frac{b}{\Pe}+\frac{1}{S},
\end{equation}
with the fitted constants $a\approx3.3$, $b\approx16$ and $\phi_g\approx0.17$ . The offset $\phi_g$ was not imposed in the fit but lies within the range of gas densities of the coexisting phases, $\phi_{\rm loc}\approx0.16$--$0.21$. The prefactor $a$, larger than the estimated $c$, absorbs the collective trapping neglected above: particles arriving behind a trapped particle are held by it, so that a dense layer forms before a full row of independently trapped particles is reached.

\section{Supplemental Movies S1 and S2}\label{app:movies}

{\emph{Content:} The two movies are part of the Supplemental Material \href{https://drive.google.com/file/d/1qxy1a99T5V2uTtS-n6Uhrz2WYaqxY8Ja/view?usp=drive_link}{Movies~S1} and \href{https://drive.google.com/file/d/1E52fMtP-xsZQtN7fk8UOAEXmi3hA8Qzb/view?usp=drive_link}{S2}~\cite{SM} . Each movie shows, side by side, the local packing fraction $\phi_{\rm loc}$ of the system without obstacle (left) and of the same system with a fixed obstacle of size $S=10$ (right; obstacle in white). the colour scale runs from $0$ to $1$. A strip below the panels shows $\psi(t)$ of both runs up to the current time, with the onset times marked (vertical dotted lines), and from $t=750$ (S1) or $t=1000$ (S2) the steady-state values (horizontal dashed line). Both movies cover $0\le t\le1500$, i.e.\ $150$ rotational relaxation times, at $25$ frames per second. Figure~\ref{fig:moviestills} shows representative frames.}

{\emph{Movie S1} ($\phi_a=0.35$, $\Pe=50$, $L=160\,r_a$, $N=2852$; frames every $\Delta t=2$). At this state point the clean system also phase separates, and the movie illustrates the kinetic role of the obstacle discussed in Sec.~\ref{sec:mobile}.}

{\emph{Movie S2} ($\phi_a=0.25$, $\Pe=100$, $L=640\,r_a$, $N=32\,595$; frames every $\Delta t=3$). At this packing fraction the clean system does not phase separate; the obstacle nucleates the dense phase, which then persists even if the obstacle is removed (Sec.~\ref{sec:tests}, Fig.~\ref{fig:removal}). }

\bibliographystyle{apsrev4-2}
\bibliography{citation}

\end{document}